\documentclass[a4paper,11pt]{article}
\usepackage{pos}
\usepackage{orcidlink}
\usepackage{hyperref}
\usepackage{subcaption, caption}
\usepackage{graphicx}
\usepackage{overpic}
\usepackage{float} 
\title{Electromagnetic probes from jet-medium interactions in heavy-ion collisions}
\author*[a]{Gojko Vujanovic\,\orcidlink{0000-0001-5397-6662}}
\affiliation[a]{Department of Physics, University of Regina, Regina, Saskatchewan S4S 0A2, Canada}
\emailAdd{gojko.vujanovic@uregina.ca}

\FullConference{13th International Conference on Hard and Electromagnetic Probes of High-Energy Nuclear Collisions
(HardProbes2026)\\
 21-26 June 2026\\
 Nashville, Tennessee, USA\\}

\abstract{
Modern simulations of relativistic heavy-ion collisions describe the nuclear medium using a multi-stage approach. Photons produced from jet-medium interactions can be used to constrain flavor hydrodynamization, thus exposing the dynamics of quark occupation number as the medium transitions from early-time Glasma to the viscous QGP fluid. A comprehensive calculation of electromagnetic radiation from jet-medium interactions at $O(e^2 g^2_s)$ and at next-to-leading twist, incorporating both Glauber gluon and Glauber quark scatterings with the nuclear medium, is proposed to study flavor hydrodynamization. Photon production from underexplored jet-medium transport coefficients associated with Glauber quark interactions is also presented. Thus, the necessary groundwork is in place to enable a new Monte Carlo event generator called JETSMITH (Jet and Electromagnetic Tomography in Strongly interacting Medium Inferred Through Higher-twist), to study jets in nuclear matter. First results of JETSMITH in the vacuum are also presented.
}
\begin{document}
\maketitle

\section{Introduction}
Two general categories of transport coefficients have been used to constrain the properties of the QGP. These categories cover two ways one can learn about a system: by studying the system directly -- done using bulk medium transport coefficients such as its viscosities \cite{JETSCAPE:2020mzn,JETSCAPE:2026hdw} -- and by studying how a known probe is modified in the medium, which gives rise jet-medium transport coefficients \cite{JETSCAPE:2021ehl,Ehlers:2024miy}. 

Production of electromangetic probes can study both of these categories, where in-medium (sometimes called ``thermal'') photon production is sensitive to the bulk transport coefficients of the QGP \cite{Gale:2021emg}, while jet-medium photons are sensitive to how a known probe is affected by the medium \cite{Kumar:2025egh}. This contribution focuses on the second set of transport coefficients, specifically we will investigate photon production from jet-medium interactions.  

Compared to jets, photons from jet-medium interactions are less sensitive to hadronization effects, thus photons can be used to do more than constraint jet-medium transport coefficients: they can be used to study how flavor composition dynamically changes as the medium produced in heavy-ion collisions evolves in a process called flavor hydrodynamization \cite{Kumar:2025egh}. As more is known about hydrodynamization of the QCD energy-momentum tensor through effective kinetic theory (and their hydrodynamic attractors) \cite{Berges:2020fwq}, than flavor hydrodynamization dynamics, photons present a unique window into the intricate flavor dynamics of heavy-ion collisions. 

The facilitate the long-term goal of studying the dynamics flavor hydrodynamization, we present a first calculation Glauber-quark-induced jet-medium transport coefficients affecting photon production and show promising results of a new jet-medium Monte Carlo simulations. 

\section{Photon production and jet-medium transport coefficients}
\begin{figure}[H]
    \centering
\begin{subfigure}[t]{0.5\textwidth}
    \includegraphics[width=1\linewidth]{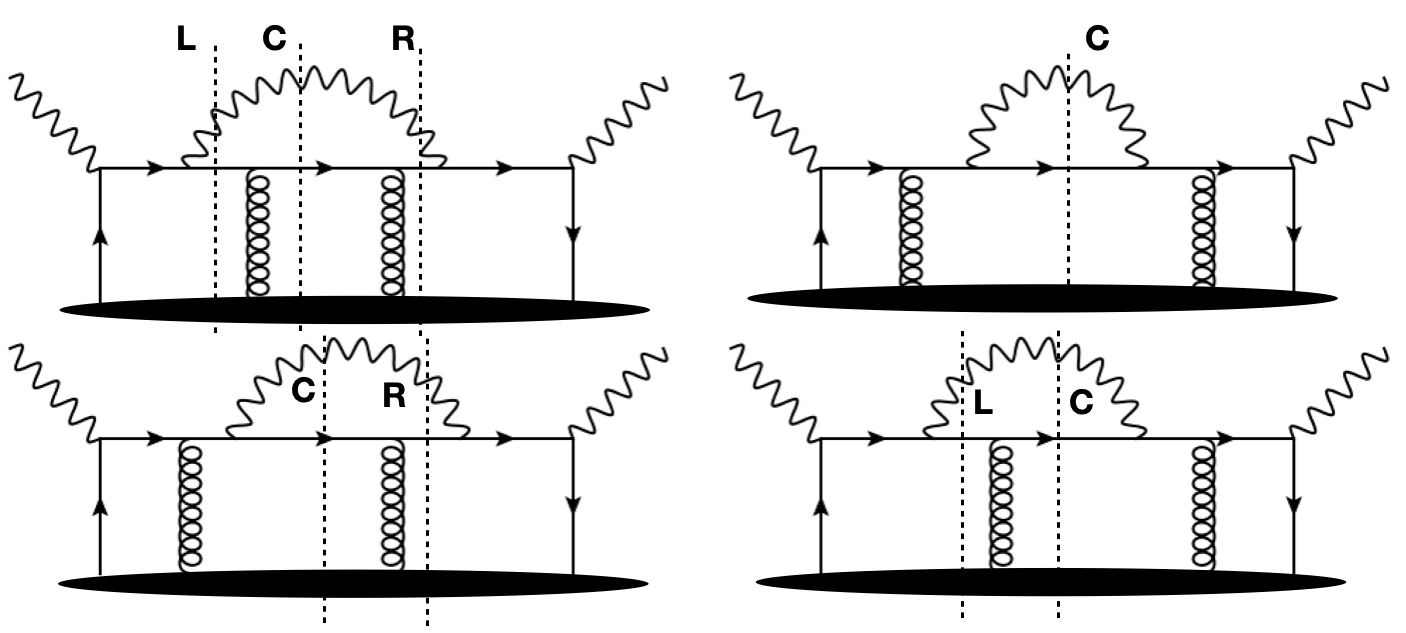}
    \caption{}
    \label{fig:SESS_diagram_photon_quark}
\end{subfigure}\vline
\begin{subfigure}[t]{0.45\textwidth}
    \includegraphics[width=1\linewidth]{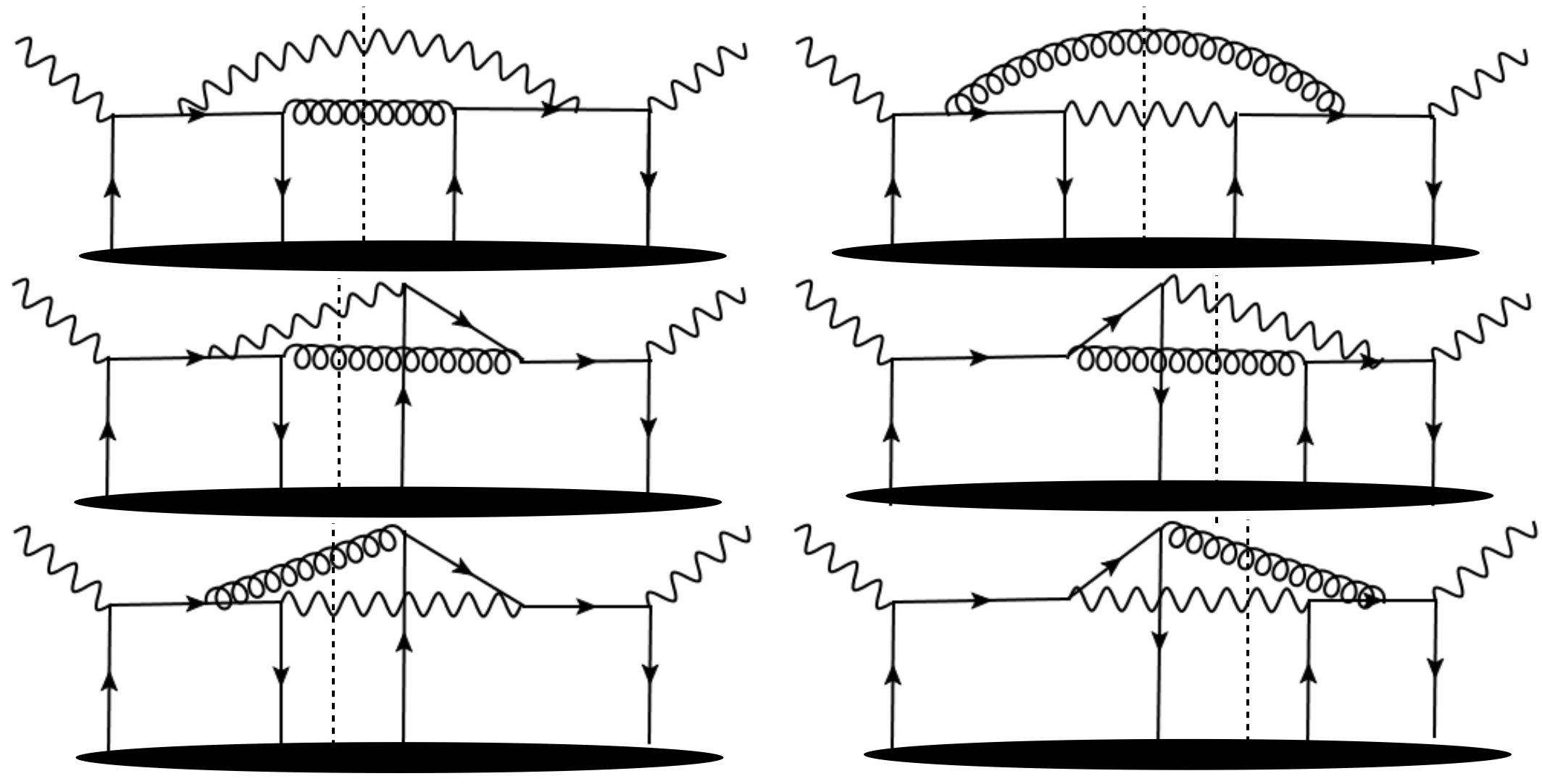}
    \caption{}
    \label{fig:SESS_diagram_photon_gluon}
\end{subfigure}
\caption{(a) Left Panel: Diagrams for medium-modified photon production $\mathcal{K}^{\rm eff}_1$, via a single Glauber gluon scattering. The cut-lines L, C, R represent the left-cut, the center-cut, and the right-cut, respectively. (b) Right Panel: Diagrams in $\mathcal{K}^{\rm eff}_2$ where Glauber quark interactions with the medium stimulate photon emission. Panels (a) and (b) are taken from \cite{Kumar:2025egh}.}\label{fig:DIS}
\end{figure}

\begin{figure}[H]
\centering
\includegraphics[width=0.6\textwidth]{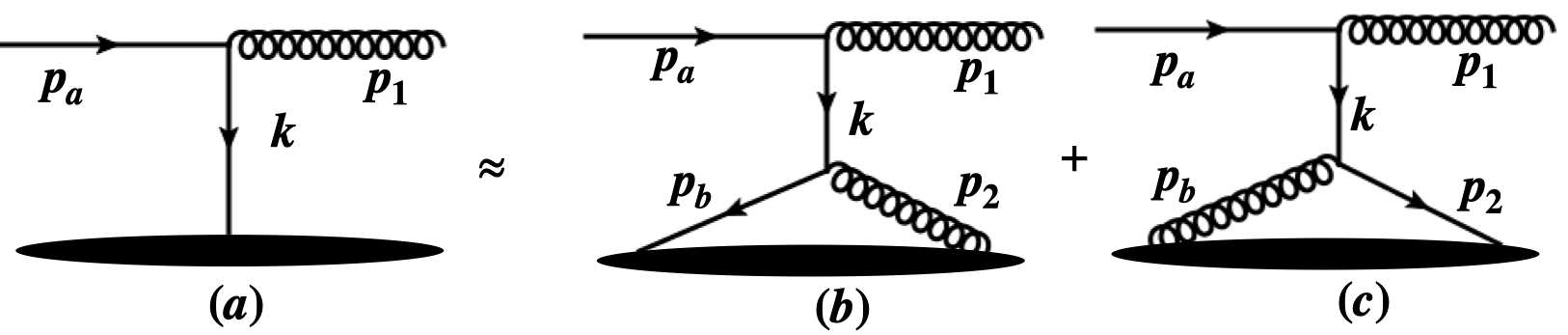}
\caption{Diagrams for quark-to-gluon conversion process in $2\to 2$ thermal QCD scattering taken from \cite{Duddy:2026idc}.}
\label{fig:fhat_diagrams}
\end{figure}

\begin{figure}[H]
\centering
\begin{subfigure}[t]{0.4\textwidth}
  \centering
  \includegraphics[width=1\linewidth]{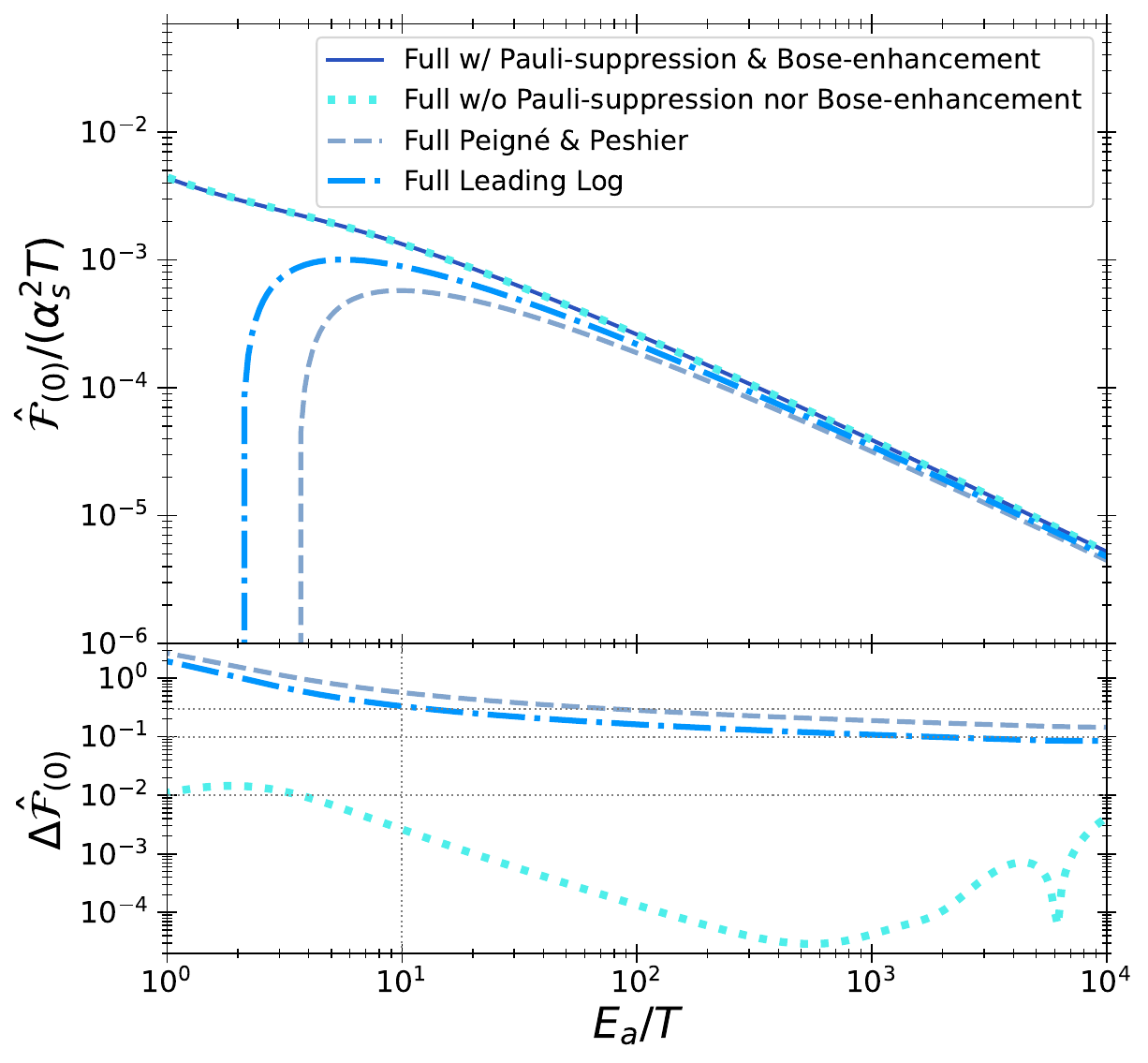}
  \caption{}
  \label{fig:F0_Full}
\end{subfigure}
\begin{subfigure}[t]{0.365\textwidth}
  \centering
  \includegraphics[width=1\linewidth]{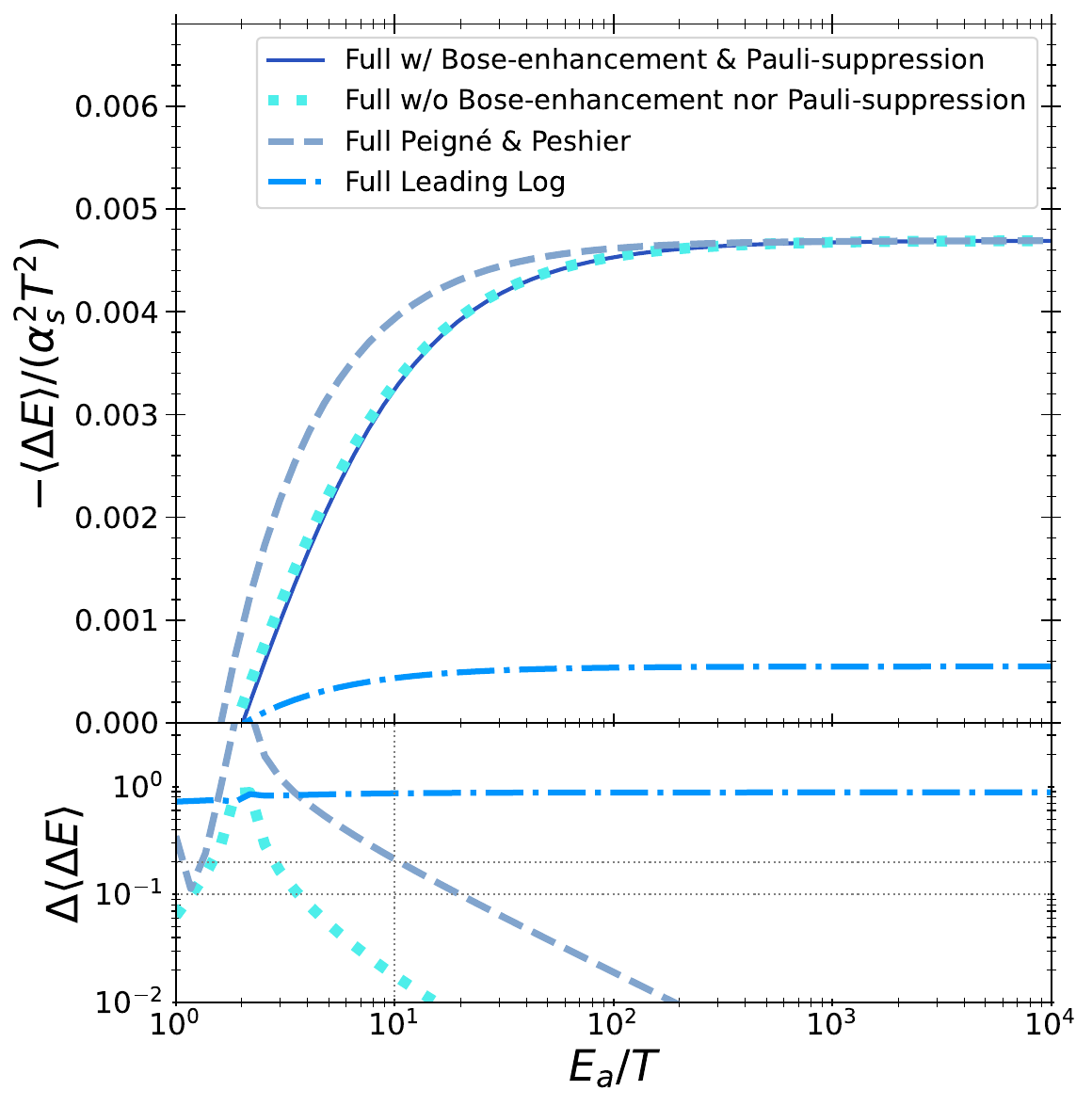}
  \caption{}
  \label{fig:DeltaE_Full}
\end{subfigure}
\begin{subfigure}[t]{0.385\textwidth}
  \centering
  \includegraphics[width=1\linewidth]{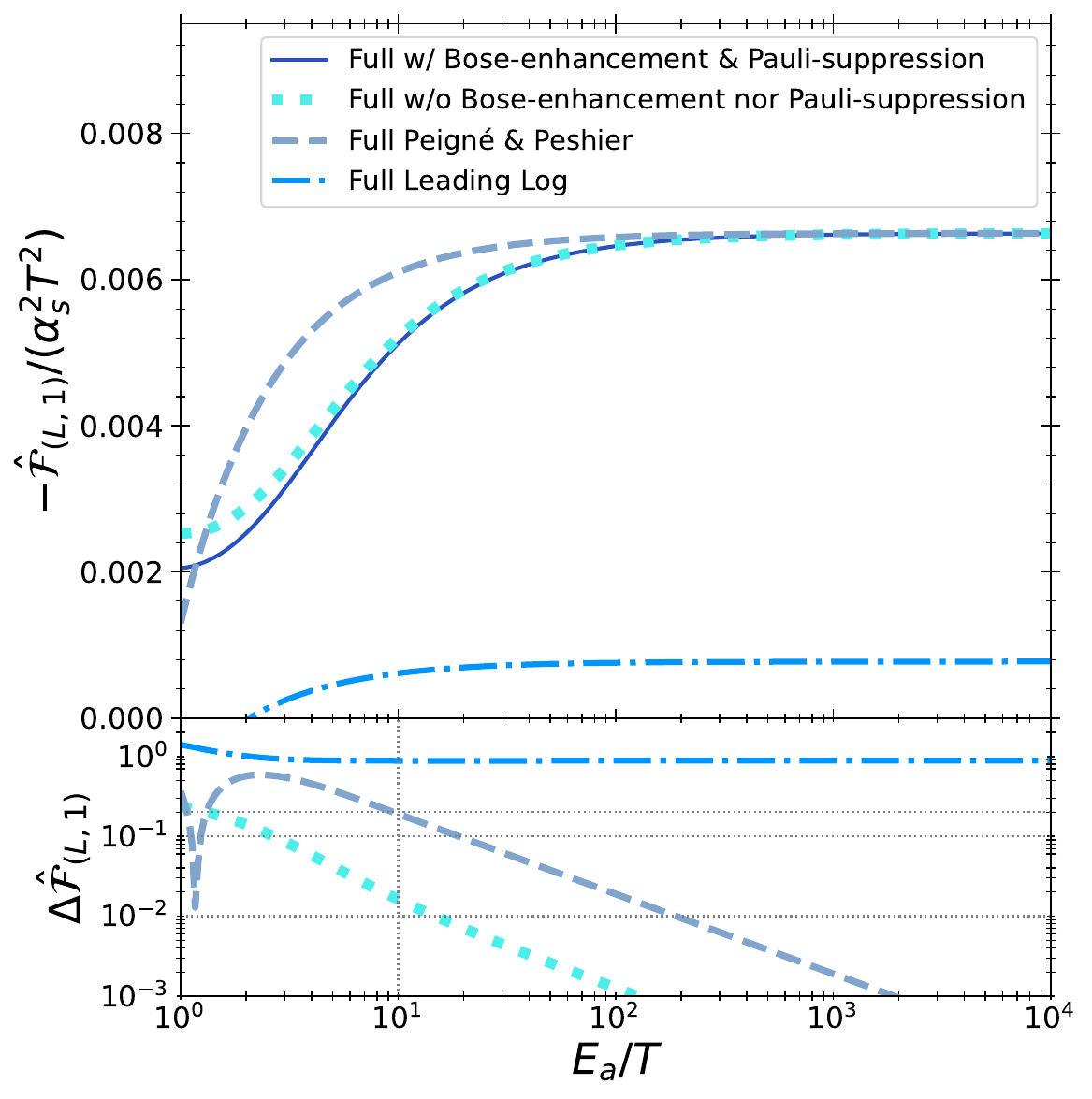}
  \caption{}
  \label{fig:FL1_Full}
\end{subfigure}
\begin{subfigure}[t]{0.38\textwidth}
  \centering
  \includegraphics[width=1\linewidth]{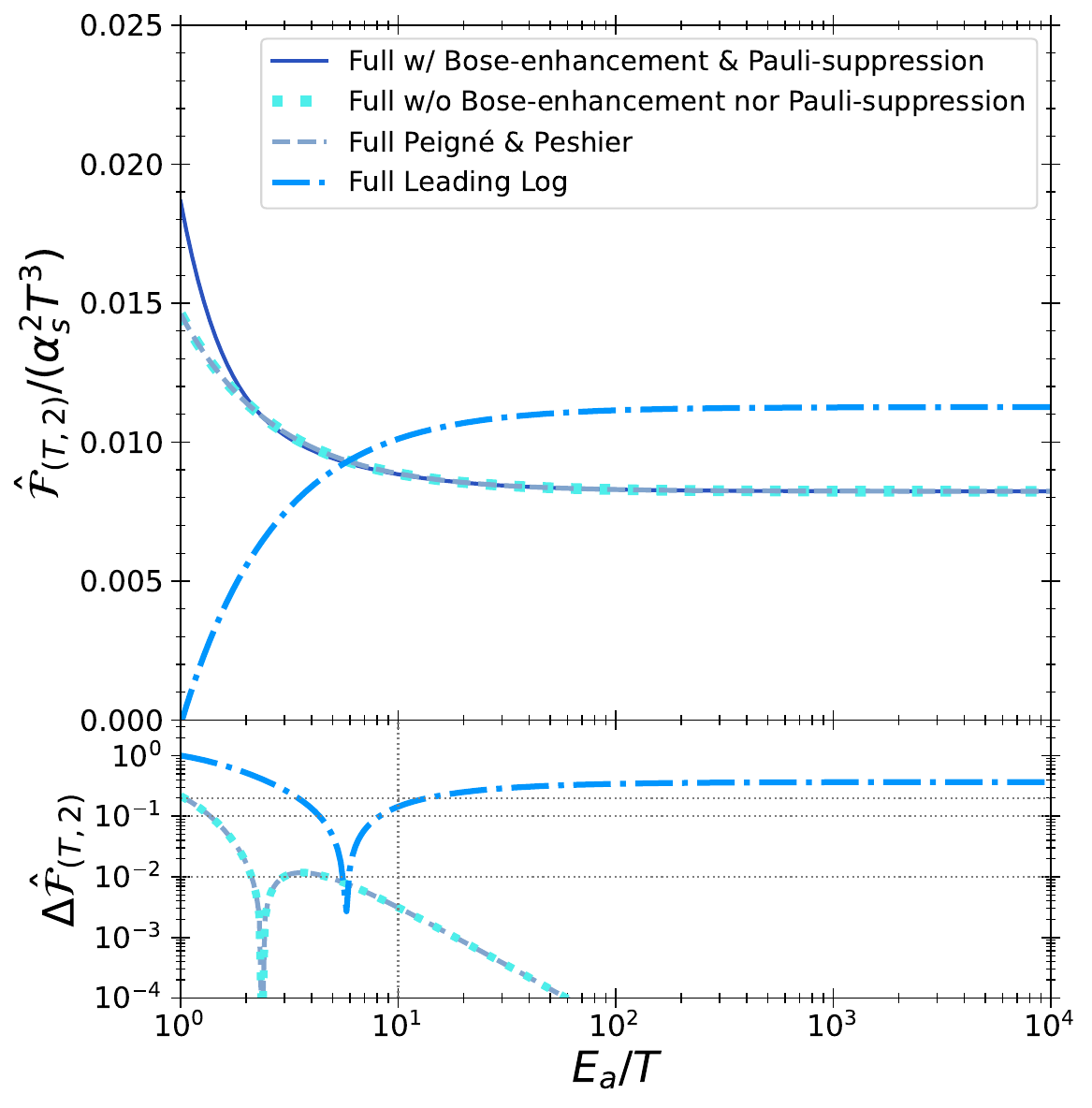}
  \caption{}
  \label{fig:FT2_Full}
\end{subfigure}
\caption{Top panel: (a) $\hat{\mathcal{F}}_{(0)}/(\alpha_s^2T)$, (b) $-\langle\Delta E\rangle/(\alpha^2_s T^2)$, (c) $-\hat{\mathcal{F}}_{(L,1)}/(\alpha_s^2 T^2)$, (d) $\hat{\mathcal{F}}_{(T,1)}/(\alpha_s^2T^3)$. Bottom panel (a-d): relative difference between various approaches $\Delta \hat{\mathcal{F}}_{(i)}\equiv\left\lvert \left[\hat{\mathcal{F}}_{(i)} -\hat{\mathcal{F}}^{\rm (approx)}_{(i)}\right]/\hat{\mathcal{F}}_{(i)}\right\rvert$.}
\label{fig:Fhats}
\end{figure}

Using the higher-twist formalism, photon production from jet-medium interactions has been computed recently \cite{Kumar:2025egh} accounting for both Glauber gluon and Glauber quark contributions to photon production. The general hadronic tensor involving a photon in the final state is given by \cite{Kumar:2025egh}
\begin{align}
W^{\mu\nu}_{i}  =\sum_{f} 2 \left[ -g^{\mu\nu}_{\perp\perp}  \right] e^2_f  \int d (\Delta X^{-}) e^{i\Delta X^{-}\left(q^{+}-\frac{M^2}{2q^-}\right)} \left\langle P \left| \bar{\psi}_{_f}(\Delta X^-) \frac{\gamma^{+}}{4} \psi_{_f}(0)\right| P\right\rangle   \times \mathcal{K}_i,
\end{align}
where $M$ is the mass of the jet-inducing quark in Fig.~\ref{fig:DIS}, $q$ is the momentum of the hard incoming photon in Deep Inelastic Scattering, and $\mathcal{K}_i$ are the collisional kernels for different species in the medium labeled by $i$. Specifically, $\mathcal{K}_1$ that accounts for interactions with Glauber gluons depicted in Fig.~\ref{fig:SESS_diagram_photon_quark}, while the interactions with Glauber quarks in $\mathcal{K}_2$ is in Fig.~\ref{fig:SESS_diagram_photon_gluon}. To extract jet-medium transport coefficients, a Maclaurin series expansion of $\mathcal{K}_i$ in terms of the exchanged Glauber parton momentum $\pmb{k}$ is used,  giving
\begin{align}
 \mathcal{K}_{i} &= g^{2}_{s} \int \frac{dy}{2\pi}\frac{d^2 \ell_{2\perp}}{(2\pi)^2} d\zeta^{-} \left[ \mathcal{R}_{(i;0)}\hat{\mathcal{O}}_{(i;0)} + \left(\frac{1}{2!}\mathcal{R}_{(i;T,2)}\hat{\mathcal{O}}_{(i;T,2)} + \frac{1}{4!}\mathcal{R}_{(i;T,4)}\hat{\mathcal{O}}_{(i;T,4)} + \cdots\right) \right.\nonumber\\ 
 &\qquad\qquad\qquad\qquad\qquad\left. +\left(\mathcal{R}_{(i;L,1)}\hat{\mathcal{O}}_{(i;L,1)} + \frac{1}{2!}\mathcal{R}_{(i;L,2)}\hat{\mathcal{O}}_{(i;L,2)} + \cdots\right)\right],
\end{align}
with
\begin{equation}
\begin{array}{ll}
\hat{\mathcal{O}}_{(1;0)}=\hat{\mathcal{A}}_{(0)}     &  \hat{\mathcal{O}}_{(2;0)}=\hat{ \mathcal{F}}_{0}  \propto \left\langle \bar{\psi}_{_f}\gamma^+\psi_{_f}\right\rangle\\
\hat{\mathcal{O}}_{(1;L,1)}=\hat{ \mathcal{A}}_{(L,1)} \propto \left\langle \left[\partial^- A^+\right]A^+\right\rangle &  \hat{\mathcal{O}}_{(2;L,1)}=\hat{ \mathcal{F}}_{L,1}\propto \left\langle \left[\partial^- \bar{\psi}_{_f}\right]\gamma^+\psi_{_f}\right\rangle\\
\hat{\mathcal{O}}_{(1;T,2)}=\hat{ \mathcal{A}}_{(T,2)}\propto\left\langle\left[\partial_\perp A^+\right]\left[\partial_\perp A^+\right]\right\rangle & \hat{\mathcal{O}}_{(2;T,2)}=\hat{ \mathcal{F}}_{T,2} = \left\langle \left[\partial_\perp \bar{\psi}_{_f}\right]\gamma^+\left[\partial_\perp \psi_{_f}\right]\right\rangle
\end{array}
\end{equation}
where $\hat{\mathcal{O}}_{(i;j,k)}$ are the jet-medium transport coefficients whose Glauber-quark-induced contributions are depicted by Feynman diagrams in Fig.~\ref{fig:fhat_diagrams}, while $\mathcal{R}_{(i;j,k)}$ contributions are provided in Ref.~\cite{Kumar:2025egh}. Note that $\hat{\mathcal{A}}_{(0)}$ doesn't contribute to energy-loss in the limit $\pmb{\ell}_{2\perp}, \pmb{k}_{\perp} \rightarrow 0$, giving rise to a gauge correction term to the nuclear parton distribution function instead. $\hat{\mathcal{A}}_{(L,1)}$ is $\hat{e}$, $\hat{ \mathcal{A}}_{(T,2)}$ is $\hat q$, while $\hat{ \mathcal{F}}_{(i,j)}$ stems from the fermionic contribution to energy-loss and have only recently been explored in Ref.~\cite{Duddy:2026idc}. The Feynman diagrams associated with $\hat{\mathcal{F}}$ are in Fig.~\ref{fig:fhat_diagrams}. While solely gluons with momentum $p_1$ appear in Fig.~\ref{fig:fhat_diagrams}, replacing $p_1$-gluons with $p_1$-photons amounts to making the following substitution $(4\alpha_s/3)\rightarrow N_q \alpha_{\rm em}$ in $\hat{\mathcal{F}}$, where $N_q$ is the square of the fractional charge associated with the incoming quark with momentum $p_a$.
Unlike Ref.~\cite{Kumar:2025egh} where the hard parton is assumed to go along the negative $z$-axis and thus $\hat{\mathcal{F}}_{L,1}\sim\langle k^-\rangle$, the approach used in Ref.~\cite{Duddy:2026idc} is one where hard parton is going along the positive $z$-axis, thus $\hat{\mathcal{F}}_{L,1}\sim\langle k^+\rangle$. To ensure that the directionality of the quark doesn't limit the usefulness of the longitudinal jet-medium transport coefficient, $\langle \Delta E\rangle\sim \langle k^0\rangle$ is provided, which together with $\langle k^+\rangle$ allows to obtain $\langle k^-\rangle$, as explained in Ref.~\cite{Duddy:2026idc}. Figure~\ref{fig:Fhats} provides fermion-induced jet-medium transport coefficients $\hat{\mathcal F}_{(i)}$ and $\langle \Delta E\rangle$ stemming from tree-level QCD processes. The results in Fig.~\ref{fig:Fhats} sum over the annihilation conrtibution in Fig.~\ref{fig:fhat_diagrams} (b) and the Compton scattering contribution in Fig.~\ref{fig:fhat_diagrams} (c), which together give the ``Full'' label is used in the legend of Fig.~\ref{fig:Fhats}.

In addition to the full tree-level result depicted by a solid line, Fig.~\ref{fig:Fhats} presents comparisons to various kinematic approximations at tree-level, including leading logarithm and other approximations \cite{Peigne:2007sd,Peigne:2008nd}. The difference between the tree-level results and various approximations is defined as $\Delta \hat{\mathcal{F}}_{(i)}$, and is depicted bottom panels of Fig.~\ref{fig:Fhats}. $\Delta \hat{\mathcal{F}}_{(i)}$ represents an estimate of the theoretical systematic uncertainty. An analogous equation to $\Delta \hat{\mathcal{F}}_{(i)}$ holds for $\langle \Delta E\rangle$ depicted in Fig.~\ref{fig:DeltaE_Full} .
\section{JETSMITH: A novel Monte Carlo event generator for jet-medium interactions}
\begin{figure}[H]
\centering
\begin{subfigure}[t]{0.36\textwidth}
  \centering
  \includegraphics[width=1\linewidth]{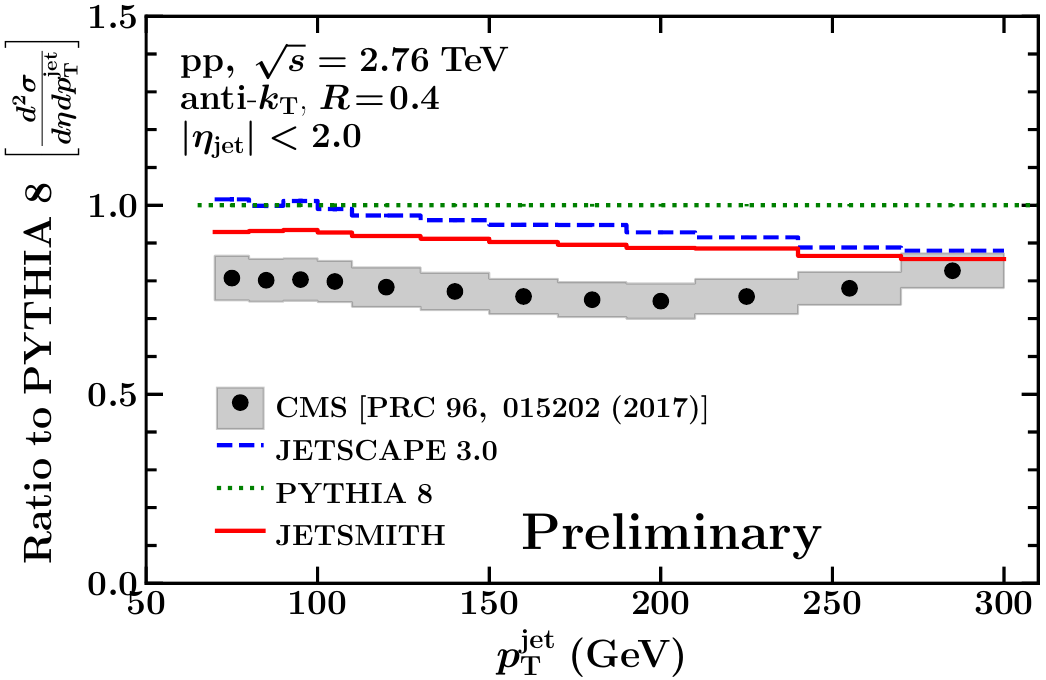}
  \caption{}
  \label{fig:F0_Full}
\end{subfigure}
\begin{subfigure}[t]{0.36\textwidth}
  \centering
  \includegraphics[width=1\linewidth]{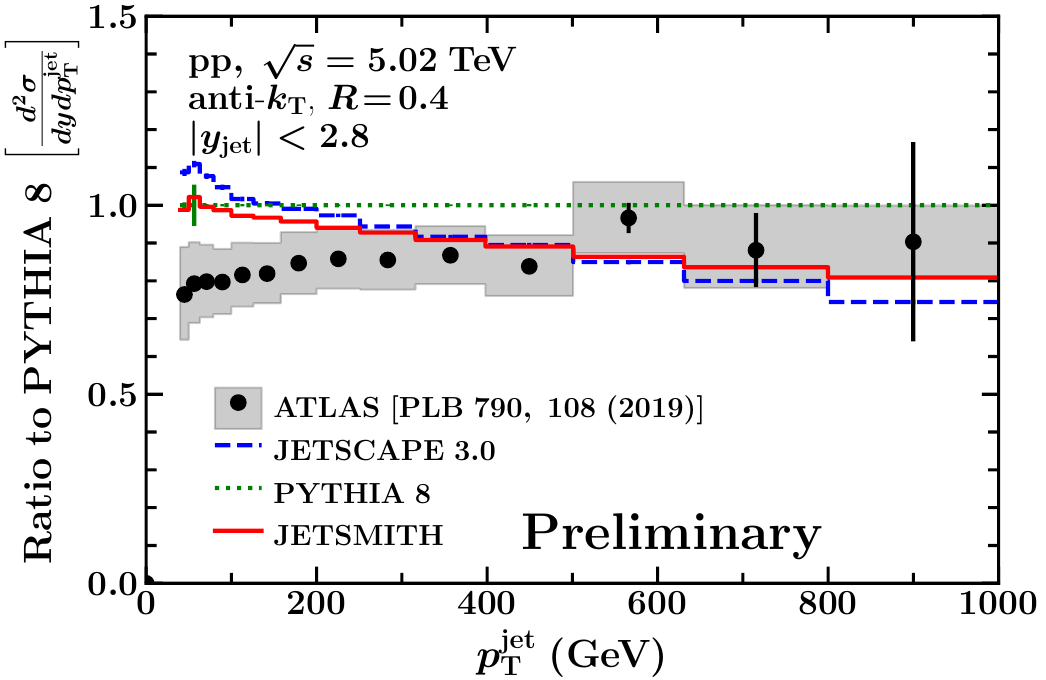}
  \caption{}
  \label{fig:F0_Full}
\end{subfigure}
\begin{subfigure}[t]{0.35\textwidth}
  \centering
  \includegraphics[width=1\linewidth]{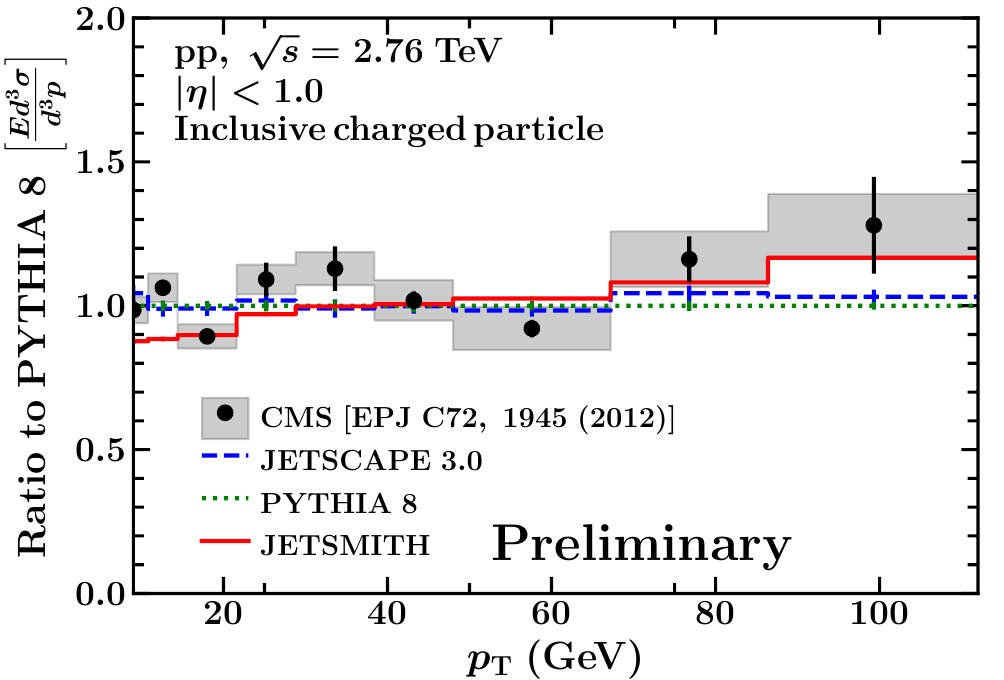}
  \caption{}
  \label{fig:F0_Full}
\end{subfigure}
\begin{subfigure}[t]{0.35\textwidth}
  \centering
  \includegraphics[width=1\linewidth]{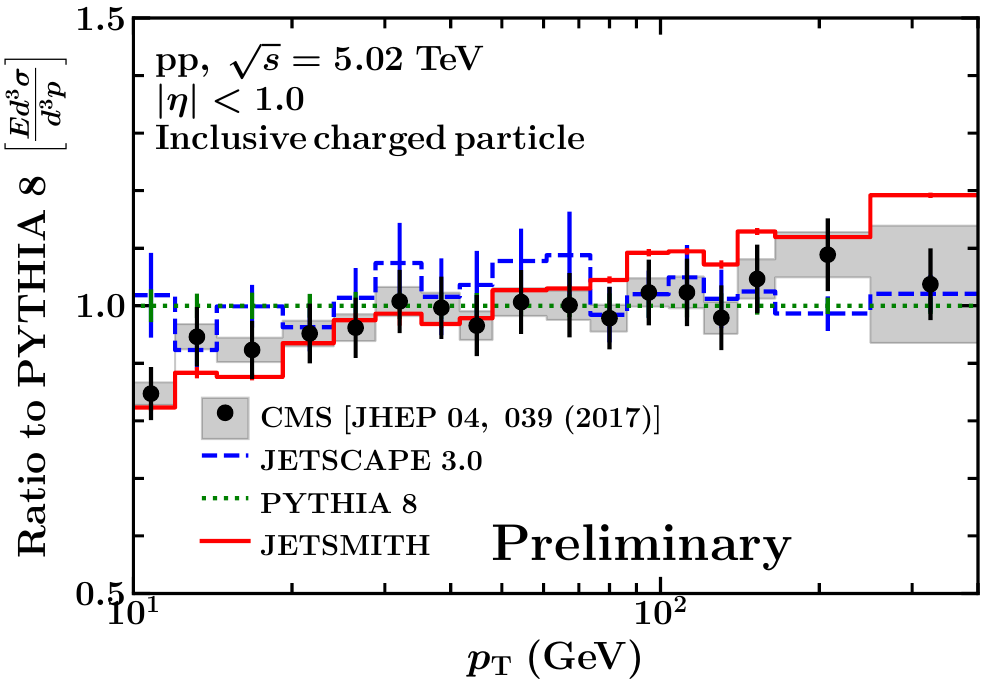}
  \caption{}
  \label{fig:F0_Full}
\end{subfigure}
\caption{Comparison of jet cross section between JETSMITH, PYTHIA, and JETSCAPE at $\sqrt{s_{NN}}=2.76$ TeV (a) and $\sqrt{s_{NN}}=5.02$ TeV (b) experimental against data. A similar comparison for inclusive charged hadrons is presented in (c-d).}
\label{fig:JETSMITH}
\end{figure}

As the fermion-induced jet-medium transport coefficients incur additional compute time, a new and numerically efficient jet-medium Monte Carlo simulation called JETSMITH (Jet and Electromagnetic Tomography in Strongly interacting Medium Inferred Through Higher-twist) is being devised. As a first step, a comparison between three Monte Carlo simulations, i.e. JETSMITH, PYTHIA, and JETSCAPE 3.0,~\footnote{JETSCAPE 3.0 is available at \url{https://github.com/JETSCAPE}.} for jet and charged hadron production cross-section in proton-proton collisions is presented in Fig.~\ref{fig:JETSMITH}. Among the tree Monte Carlo simulations presented, preliminary results show that JETSMITH improves the comparison to data. JETSMITH is a module implemented inside a private fork of the JETSCAPE framework where further tests ensuring its accuracy are ongoing.   

\section{Conclusion and Outlook}
Photon production from jet-medium interactions in the higher-twist formalism, including heavy-quark mass scale, coherence effects, along with the contribution from both Glauber quarks and gluons has been devised in Ref.~\cite{Kumar:2025egh}. The previously underexplored transport coefficients from interaction with Glauber quarks, labeled herein as $\hat{\mathcal{F}}_{(i)}$, was first presented at this Conference, and are now compiled with details in Ref.~\cite{Duddy:2026idc}. A novel  jet-medium Monte Carlo simulation, called JETSMITH, is being developed that will include all of these results. Once complete, jet-medium photons from JETSMITH will become a useful tool to study pre-hydrodynamical behavior of the nuclear medium, where the strength of $\hat{\mathcal{F}}_{(i)}$ will vary as the flavor occupation number changes and the QGP is created. Combining jet-medium photons with other photon sources~\cite{Banerjee:2026hlm,Gotz:2021dco,Gale:2021emg}, presents a tantalizing opportunity to study flavor hydrodynamization in detail. 

This work was supported by the Canada Research Chair under Grant Number CRC-2022-00146, the Natural Sciences and Engineering Research Council (NSERC) of Canada under Grant Number SAPIN-2023-00029, and the Canadian Foundation for Innovation John R. Evans Leaders Fund under Grant Number 44100.
\bibliographystyle{h-physrev3}
\bibliography{references}
\end{document}